\PassOptionsToPackage{unicode}{hyperref}
\PassOptionsToPackage{hyphens}{url}
\PassOptionsToPackage{dvipsnames,svgnames*,x11names*}{xcolor}
\documentclass[
  11pt,
]{article}
\usepackage{amsmath,amssymb}
\usepackage{lmodern}
\usepackage{iftex}
\ifPDFTeX
  \usepackage[T1]{fontenc}
  \usepackage[utf8]{inputenc}
  \usepackage{textcomp} % provide euro and other symbols
\else % if luatex or xetex
  \usepackage{unicode-math}
  \defaultfontfeatures{Scale=MatchLowercase}
  \defaultfontfeatures[\rmfamily]{Ligatures=TeX,Scale=1}
\fi
\IfFileExists{upquote.sty}{\usepackage{upquote}}{}
\IfFileExists{microtype.sty}{% use microtype if available
  \usepackage[]{microtype}
  \UseMicrotypeSet[protrusion]{basicmath} % disable protrusion for tt fonts
}{}
\makeatletter
\@ifundefined{KOMAClassName}{% if non-KOMA class
  \IfFileExists{parskip.sty}{%
    \usepackage{parskip}
  }{% else
    \setlength{\parindent}{0pt}
    \setlength{\parskip}{6pt plus 2pt minus 1pt}}
}{% if KOMA class
  \KOMAoptions{parskip=half}}
\makeatother
\usepackage{xcolor}
\IfFileExists{xurl.sty}{\usepackage{xurl}}{} % add URL line breaks if available
\IfFileExists{bookmark.sty}{\usepackage{bookmark}}{\usepackage{hyperref}}
\hypersetup{
  pdftitle={Are Extreme Price Spikes Recurrent? Raw Persistence and Characteristic-Based Explanations in Low-Priced Chinese A-Shares},
  pdfauthor={Baocheng Zeng},
  pdfkeywords={extreme returns; speculative trading; price reversals;
low-priced stocks; Chinese A-shares; predictive validity},
  colorlinks=true,
  linkcolor={black},
  filecolor={Maroon},
  citecolor={Blue},
  urlcolor={blue},
  pdfcreator={LaTeX via pandoc}}
\usepackage[margin=1in]{geometry}
\usepackage{longtable,booktabs,array}
\usepackage{tabularx}
\usepackage{calc} % for calculating minipage widths
\usepackage{etoolbox}
\makeatletter
\patchcmd\longtable{\par}{\if@noskipsec\mbox{}\fi\par}{}{}
\makeatother
\IfFileExists{footnotehyper.sty}{\usepackage{footnotehyper}}{\usepackage{footnote}}
\makesavenoteenv{longtable}
\usepackage{graphicx}
\makeatletter
\def\maxwidth{\ifdim\Gin@nat@width>\linewidth\linewidth\else\Gin@nat@width\fi}
\def\maxheight{\ifdim\Gin@nat@height>\textheight\textheight\else\Gin@nat@height\fi}
\makeatother
\setkeys{Gin}{width=\maxwidth,height=\maxheight,keepaspectratio}
\makeatletter
\def\fps@figure{htbp}
\makeatother
\ifLuaTeX
  \usepackage{selnolig}  % disable illegal ligatures
\fi

\title{Are Extreme Price Spikes Recurrent? Raw Persistence and
Characteristic-Based Explanations in Low-Priced Chinese A-Shares}
\author{Baocheng Zeng\\
Tsinghua University\\
\href{mailto:z115437585764@zuaa.zju.edu.cn}{\nolinkurl{z115437585764@zuaa.zju.edu.cn}}}
\date{}

\begin{document}
\maketitle
\begin{abstract}
We test whether low-priced Chinese A-share stocks with completed
historical spike-and-reversal episodes are more likely to experience
another extreme price spike. Using 22,192,310 daily observations for
5,485 listed codes from January 2010 through August 2026, we construct a
point-in-time panel of 1,667,645 eligible stock-days. A spike is a
20-trading-day adjusted-price increase of at least 30\%; a completed
Spike-Revert episode additionally requires a 70\% retracement within 60
trading days. In the raw panel, the future 60-day probability of another
+30\% spike rises from 17.79\% after zero historical episodes to
19.61\%, 20.97\%, and 22.49\% after one, two, and at least three
episodes. The pre-specified at-least-one versus zero probability
difference is 2.81 percentage points, with a stock-cluster bootstrap
95\% interval of 1.86-3.78 percentage points. The raw gradient survives
alternative event definitions and a 20-day periodic panel. However, it
disappears after point-in-time price, market capitalization, circulating
capitalization, and turnover controls and turns negative when price-base
and calendar/industry effects are included. Chronological discrimination
remains modest (AUC about 0.55). The evidence therefore supports a
boundary-condition interpretation: recurrent spike patterns are visible
unconditionally but do not form a robust stand-alone stock
susceptibility after observable characteristics and calendar composition
are considered.
\end{abstract}

\hypertarget{introduction}{%
\section{1. Introduction}\label{introduction}}

Large short-horizon price increases followed by substantial reversals
are a persistent object of attention in retail-oriented equity markets.
In informal market commentary, a stock that has completed this pattern
repeatedly is often treated as intrinsically prone to another price
spike. The belief is appealing because it converts a visually
recognizable historical pattern into a forecastable stock
characteristic. It is also empirically demanding: repeated-event counts
may proxy for low prices, small size, high turnover, volatility, market
regimes, or industry composition rather than a persistent stock-specific
susceptibility.

This paper asks a deliberately narrow question: do low-priced Chinese
A-share stocks with more completed historical spike-and-reversal
episodes face a higher probability of another extreme price increase? We
study observable price behavior and do not infer manipulation,
controlling shareholders, or an identifiable speculative operator from
OHLCV data. Our object is the conditional probability

\[
P(\text{FutureSpike}_{i,t} \mid \text{PastSpikeRevertCount}_{i,t}, X_{i,t}),
\]

where all historical features and controls are point-in-time observable
at date (t), and the outcome is constructed strictly from dates after
(t).

We make three contributions. First, we provide a transparent episode
definition that separates threshold crossing, peak identification,
reversal completion, and information availability. This distinction
prevents a common look-ahead error: an event is not counted as a
completed Spike-Revert episode before its 60-trading-day reversal window
has ended. Second, we document the raw recurrence pattern in a long
daily panel covering 2010-2026 and report effect sizes, stock-cluster
uncertainty, non-overlapping samples, timing buckets, and a finite
pre-specified robustness matrix. Third, we show that the raw gradient is
not a robust stand-alone anomaly. It attenuates and reverses after
available point-in-time valuation, turnover, price-base, recency,
calendar and industry controls on the covered sample, and its
chronological predictive performance is modest.

The distinction between raw persistence and controlled predictability is
central. In the raw panel, future +30\% spike incidence over 60 trading
days rises monotonically from 17.79\% after zero completed episodes to
22.49\% after at least three. Yet the full-control count coefficient is
negative and borderline insignificant. Thus, repeated historical
patterns contain information in an unconditional sense, but much of that
information appears to reflect observable characteristics and market
composition. The contribution is therefore a boundary-condition result
rather than a profitable trading anomaly.

\hypertarget{related-literature-and-hypotheses}{%
\section{2. Related literature and
hypotheses}\label{related-literature-and-hypotheses}}

The study relates to four broad areas: extreme returns and reversals,
lottery-like and low-priced stocks, speculative trading and limits to
arbitrage, and empirical predictability in emerging equity markets. The
common empirical difficulty is separating persistent firm-level exposure
from state-dependent market conditions. A stock may display repeated
extreme returns because it repeatedly enters a low-price/high-turnover
state, not because an immutable susceptibility exists.

The lottery-stock literature explains why extreme positive returns may
attract demand independently of expected cash flows. Bali, Cakici, and
Whitelaw (2011) use the maximum daily return in the previous month to
capture lottery-like payoffs and document that stocks with high maxima
subsequently earn lower returns after controlling for size, momentum,
reversal, liquidity, and skewness. Low nominal prices and a small chance
of a spectacular gain make the payoff distribution especially salient to
retail investors. Our outcome differs from the conventional MAX anomaly:
we do not ask whether high-MAX stocks subsequently underperform on
average. We ask whether a completed rise-and-reversal episode predicts
the occurrence of another large positive return, and whether repeated
completed episodes contain incremental information.

The speculative-trading literature suggests that turnover and
disagreement may jointly generate high prices, volatility, and
subsequent correction. Scheinkman and Xiong (2003) provide a theoretical
mechanism in which overconfidence and disagreement create a resale
option and speculative bubbles. In Chinese equities, Fong (2009)
documents speculative features in A-share return distributions, while
Zhang, Li, and Xu (2024) construct a firm-level speculative-trading
measure that explains apparent anomalies. These studies motivate our
control sequence. If recurrence disappears after turnover, size, nominal
price, and market-state controls, repeated historical episodes may
identify recurring speculative states rather than persistent firm-level
susceptibility.

The paper also connects to return-reversal evidence. Chinese equity
markets display strong reversal patterns and institutional features that
can affect the speed of price correction. Yu, Fung, and Leung (2019)
document short-horizon reversals across major Chinese boards. Liu et
al.~(2023) show that reversal-arbitrage intensity varies through time
and can generate boom-and-bust behavior in correction strategies. Our
empirical hazard result---a peak in future-spike incidence 61-120
trading days after a completed event---is consistent with state
dependence, although the current design cannot identify a unique
mechanism.

Manipulation research provides an important boundary. Aggarwal and Wu
(2006) use enforcement cases and show that manipulation episodes can
feature rising prices, elevated liquidity and volatility, and subsequent
declines. Our study lacks enforcement labels and therefore deliberately
avoids classifying any detected event as manipulation. The event
definition is a statistical description of prices. This choice narrows
the claim but improves replicability and prevents the paper from
inferring intent from OHLCV data alone.

Our primary hypothesis is recurrence:

\textbf{H1.} The probability of a future price spike increases with the
number of completed historical Spike-Revert episodes.

We treat H1 as a descriptive first-stage hypothesis, not a causal
statement. The stronger interpretation requires stability after
conventional controls:

\textbf{H2.} The recurrence gradient survives point-in-time price, size,
turnover, price-base, recency, industry, and calendar controls.

Timing need not be monotone. A completed reversal may be followed by a
cooling-off period, renewed speculative attention, or permanent
dissipation:

\textbf{H3.} Future spike incidence varies non-monotonically with
trading days since the last completed event.

Finally, a useful predictive regularity should survive chronological
evaluation:

\textbf{H4.} A model trained on early years produces economically
meaningful future-spike lift in later years.

The hypotheses form an explicit hierarchy. H1 can hold while H2 fails:
an unconditional pattern may be genuine but attributable to observable
states. H3 concerns timing conditional on an event history and does not
rescue H2. H4 asks whether available information is stable enough to
rank later observations, but a positive H4 does not imply profitability.
This hierarchy prevents the paper from replacing a failed structural
claim with a different success criterion after observing the results.

\hypertarget{institutional-setting-and-empirical-motivation}{%
\subsection{2.1 Institutional setting and empirical
motivation}\label{institutional-setting-and-empirical-motivation}}

Chinese A-shares provide a useful setting for this question because
nominal-price segmentation, retail participation, trading suspensions,
daily price limits, and episodic changes in market-wide sentiment make
extreme-return states both visible and time varying. A fixed RMB price
screen does not define a permanent firm category: firms enter the
low-price universe after declines, corporate actions, or changes in
valuation, and leave after appreciation. This mobility makes
point-in-time construction essential and also creates a natural test of
whether historical episode counts add information beyond the current
state.

Daily price limits affect the mapping between latent demand and observed
returns. An extreme monthly increase may be distributed across
consecutive limit moves rather than appearing as one outlier day, and a
later correction can likewise unfold over several sessions. Our 20-day
cumulative definition accommodates such paths without attempting to
model intraday execution. Excluding paused and ST observations at each
observation date avoids mixing actively tradable low-priced stocks with
securities subject to distinct labels or trading conditions. These
screens define the evaluation universe; they do not delete a stock's
earlier valid price history from event detection.

The long sample is important because market regimes differ sharply. The
2015 boom-and-bust period, later deleveraging episodes, the
registration-based listing reforms, and the post-2020 period differ in
aggregate return opportunities and composition. A recurrence pattern
pooled across these regimes can emerge because high-count observations
are concentrated in high-spike years. Year and month effects therefore
serve an economic role: they test whether the count distinguishes stocks
within broadly similar calendar states rather than merely recalling
which stocks were active during market-wide episodes.

The empirical question also has a behavioral interpretation. Investors
frequently compress a complicated price history into a type---``a stock
that has spiked before.'' Such categorization may be useful because
history contains information, but it can overstate persistence if the
type is simply a noisy summary of low price, small capitalization,
turnover, and recent price displacement. The paper recreates that belief
with a transparent count and then decomposes it. This structure makes a
null or reversed controlled result informative: it identifies the
conditions under which pattern-based extrapolation ceases to add
information.

\hypertarget{data}{%
\section{3. Data}\label{data}}

\hypertarget{source-and-sample-construction}{%
\subsection{3.1 Source and sample
construction}\label{source-and-sample-construction}}

We obtain daily Chinese A-share data from JQData/JoinQuant. The raw
download contains 22,192,310 stock-day rows for 5,485 listed codes from
4 January 2010 to 31 August 2026. The fields include adjusted and
nominal prices, trading volume, transaction value, pause status, ST
status, and listing date. Separate point-in-time files provide market
capitalization, circulating market capitalization, turnover ratio, and
dated industry classifications.

At each observation date, the baseline sample retains an A-share stock
when its unadjusted nominal closing price is below RMB 5, it is not ST,
and it is not paused. The low-price filter is applied by stock-date
rather than by the terminal stock list, avoiding survivor and
future-price selection. This procedure yields 1,667,645 eligible
stock-days across 2,029 stocks. The primary 60-day outcome is complete
for 1,518,374 observations across 1,983 stocks; terminal observations
without a full forward window remain missing rather than being coded as
zero.

The daily valuation files cover 29.63\% of eligible panel rows, while
dated industry classifications cover 99.23\%. The full-control model
therefore uses a complete-case subsample and is not represented as a
full-panel estimate.

\hypertarget{coverage-and-selection}{%
\subsection{3.2 Coverage and selection}\label{coverage-and-selection}}

The raw download is intentionally broad: every code appearing in annual
point-in-time security lists is retained, including observations before
listing and after delisting as missing price rows. Each code therefore
has the same calendar skeleton in the raw cache, but only valid trading
observations enter event construction. This structure explains the
approximately 37\% missing rate in raw price fields and does not imply
missingness in the eligible panel.

The low-price universe is highly time varying. A stock can enter when
its nominal price falls below RMB 5 and leave after an appreciation. We
preserve its full adjusted-price history internally so that event
detection and historical features are not truncated at entry into the
low-price state. The eligibility filter is applied only after features
and outcomes are constructed. This sequencing is essential: downloading
only stocks that are low priced at the sample endpoint would create
survivor bias, while detecting events only within currently eligible
segments would discard relevant historical episodes.

Valuation coverage is more limited than price coverage because the
platform export returns valuation rows only for covered stock-days. We
therefore present three layers of evidence: a broad raw panel, a
covered-sample count-only model, and nested control models on the same
covered sample. The covered-sample count-only coefficient remains
positive, demonstrating that simple coverage selection does not
mechanically erase the raw relation. The effect disappears only after
price, market capitalization, circulating capitalization, and turnover
are included.

\hypertarget{data-integrity}{%
\subsection{3.3 Data integrity}\label{data-integrity}}

The processing pipeline caches licensed raw files locally, preserves
machine-readable manifests, and runs no-look-ahead tests. There are no
duplicate stock-date observations in the final panel. All retained rows
satisfy the nominal-price, ST and pause filters. Synthetic tests verify
threshold crossing, reversal acceptance/rejection, cooldown
de-duplication, strict future labels, information-date availability, and
the 750-trading-day historical lookback.

We also perform a visual audit of twenty detected episodes. The plots
display the adjusted-price path around the selected peak and report the
continuous retracement ratio. These examples reveal why we retain both
the continuous measure and the binary event flag: visually similar
episodes can fall on different sides of the 70\% threshold, and a
credible robustness matrix must show that the main pattern is not
created by one cutoff.

\hypertarget{event-construction-and-variables}{%
\section{4. Event construction and
variables}\label{event-construction-and-variables}}

\hypertarget{spike-and-reversal-episodes}{%
\subsection{4.1 Spike and reversal
episodes}\label{spike-and-reversal-episodes}}

For stock (i), a threshold crossing occurs on trading day (t) when
adjusted close has risen at least 30\% over the previous 20 trading
days:

\[
P_{i,t}/P_{i,t-20}-1 \geq 0.30.
\]

We allow ten trading days after the first crossing to identify the
episode peak. Consecutive crossings within a 40-trading-day cooldown are
de-duplicated. From the peak, we inspect the next 60 trading days and
compute

\[
\text{Retracement}=\frac{P_{\mathrm{peak}}-P_{\mathrm{post\mbox{-}peak\ min}}}
{P_{\mathrm{peak}}-P_{\mathrm{start}}}.
\]

The episode is classified as Spike-Revert when retracement is at least
70\%. Crucially, the episode becomes available as a historical feature
only at the end of the reversal window. Historical event counts use only
completed episodes whose crossing dates lie within the previous 750
trading observations.

The information-date convention is conservative. A reversal may occur
before the end of the 60-day window, but the baseline feature waits
until the full window has elapsed. This avoids assigning earlier
information dates to episodes that reverse quickly. It also explains why
the shortest post-completion recency bucket contains relatively few
rows: after completion, a stock must again satisfy the low-price filter
and possess a complete forward label.

\hypertarget{outcomes-and-controls}{%
\subsection{4.2 Outcomes and controls}\label{outcomes-and-controls}}

The primary outcome, \texttt{FutureSpike30\_60}, equals one when the
maximum adjusted close during trading days (t+1,ldots,t+60) is at least
30\% above the observation-date close. Secondary outcomes use 20- and
120-day horizons and a 20\% threshold. Forward windows never include
date (t).

Controls include log nominal price, log market capitalization, log
circulating market capitalization, log turnover, trailing price-base
width, distance from the trailing base, and trading days since the last
completed event. Full specifications include year, month, and industry
fixed effects. Standard errors are clustered by stock.

The price-base variables summarize the trailing 750-observation
adjusted-price distribution. \texttt{BaseWidth} is the interquantile
range from the 20th to 80th percentile divided by the rolling median.
\texttt{CurrentBaseDistance} is the absolute percentage distance between
current adjusted price and that median. They enter as continuous
variables rather than hard screens. For event recency, observations
without a previous completed event receive a separate indicator; their
recency value is set to zero only after the indicator is created.

\hypertarget{empirical-design}{%
\section{5. Empirical design}\label{empirical-design}}

The core table groups observations by completed historical event count:
0, 1, 2, and at least 3. We report group probabilities, Wilson
intervals, numbers of observations and stocks, an ordered-count slope,
and a stock-cluster bootstrap for the pre-specified at-least-one minus
zero contrast.

Because adjacent daily outcomes overlap, we repeat the core table on a
periodic panel retaining every 20th eligible observation within each
stock. We also report a finite one-at-a-time robustness matrix over
price cutoffs (RMB 3/5/8), spike windows (10/20/40 days), spike
thresholds (20/30/40\%), retracement thresholds (50/60/70/80\%), and
historical lookbacks (500/750/1000 days). These definitions were fixed
before interpreting the full-sample result.

For control models, we estimate binomial GLMs with stock-clustered
standard errors. The sequence adds price/valuation/turnover
characteristics and then price-base, recency, calendar, and industry
effects. Due to valuation coverage, controlled estimates are explicitly
labeled complete-case results.

For chronological prediction, models are trained on 2010-2019
observations and evaluated on 2020-2026 observations. We report AUC,
Brier score, realized event rates by predicted-probability decile, and
top-decile lift over the test baseline. Random train-test splitting is
not used for the primary OOS result.

\hypertarget{inference-and-dependence}{%
\subsection{5.1 Inference and
dependence}\label{inference-and-dependence}}

Daily forward windows overlap mechanically. Broad-panel Wilson intervals
describe binomial uncertainty but do not account for dependence;
inferential emphasis therefore falls on the stock-cluster bootstrap and
the periodic panel. The bootstrap resamples whole stocks and recomputes
the at-least-one versus zero probability difference from stock-level
sufficient statistics. This preserves within-stock serial dependence
while avoiding huge temporary data frames.

The ordered-count statistic is a descriptive linear-probability slope.
An analytic permutation-null approximation is used because explicitly
permuting 1.5 million labels thousands of times is computationally
wasteful; its tail probability is below floating-point precision.
Statistical significance is not the contribution---the effect size and
its attenuation under controls are.

\hypertarget{common-sample-control-sequence}{%
\subsection{5.2 Common-sample control
sequence}\label{common-sample-control-sequence}}

To distinguish characteristic attenuation from data-coverage selection,
control models follow a nested sequence. Model 1 uses the full panel and
count alone. Model 2 re-estimates the count-only coefficient on the
valuation-covered sample. Model 3 adds nominal price, total
capitalization, circulating capitalization, and turnover on that same
sample. Model 4 adds price-base variables plus year, month, and industry
fixed effects. Model 5 additionally includes recency and an indicator
for whether recency is observed. This sequence holds the sample fixed
after Model 2.

\hypertarget{prediction-design}{%
\subsection{5.3 Prediction design}\label{prediction-design}}

The OOS exercise is intentionally simple. Logistic regression is
estimated once on early data; no rolling hyperparameter search or random
split is used. Raw-feature and controlled models are evaluated on their
own available samples, so their AUCs are not a formal horse race. AUC
measures global ranking, Brier score measures probabilistic accuracy,
and top-decile lift measures concentration in the extreme-score tail.

\hypertarget{regression-specification-and-estimand}{%
\subsection{5.4 Regression specification and
estimand}\label{regression-specification-and-estimand}}

The nested regressions use a binomial generalized linear model with a
logit link. In the richest specification,

\[
\Pr(Y_{i,t}=1\mid Z_{i,t})=\Lambda(\alpha+\beta C_{i,t}+\gamma'X_{i,t}+\delta'B_{i,t}+\rho'R_{i,t}+\eta_{\mathrm{year}}+\mu_{\mathrm{month}}+\kappa_{\mathrm{industry}}),
\]

where \(C\) is the completed-event count capped at 20, \(X\) contains
log nominal price, log total and circulating market capitalization, and
log one-plus-turnover, \(B\) contains the two trailing price-base
variables, and \(R\) contains recency plus a recency-observed indicator.
The cap prevents a handful of exceptionally high counts from dominating
a linear count term. Standard errors are clustered by stock. The
reported coefficient \(\beta\) is a conditional log-odds contrast per
additional event, not a probability-point marginal effect and not a
causal parameter.

The regression sequence is designed as a decomposition. Model 1 measures
the full-panel association. Model 2 applies the complete-control sample
restriction without adding controls. Model 3 adds conventional stock
characteristics; Model 4 adds price-base variables and calendar/industry
fixed effects; Model 5 adds recency. Comparing Models 2 and 3 holds
observations fixed and isolates characteristic adjustment. Comparing
Models 4 and 5 asks whether count retains a separate role after the time
since the most recent episode is represented.

The design does not include stock fixed effects in the main conference
draft. For firms whose event count changes infrequently, stock fixed
effects would identify the coefficient from a much narrower set of
within-stock transitions and could amplify incidental-parameter concerns
in a nonlinear model. More importantly, the main question concerns
whether the count acts as a useful observable stock-date characteristic,
not whether an episode has a causal treatment effect. We therefore
emphasize clustered uncertainty, common-sample nesting, calendar and
industry composition, and chronological validation.

\hypertarget{results}{%
\section{6. Results}\label{results}}

\hypertarget{raw-recurrence}{%
\subsection{6.1 Raw recurrence}\label{raw-recurrence}}

\begingroup
\small
\begin{tabularx}{\textwidth}{@{}Xrrrr@{}}
\toprule
Past completed episodes & N & Stocks & FutureSpike30\_60 & Wilson 95\%
CI \\
\midrule
0 & 538,492 & 1,501 & 17.79\% & {[}17.69\%, 17.89\%{]} \\
1 & 484,663 & 1,598 & 19.61\% & {[}19.50\%, 19.72\%{]} \\
2 & 300,938 & 1,341 & 20.97\% & {[}20.83\%, 21.12\%{]} \\
\textgreater=3 & 194,281 & 886 & 22.49\% & {[}22.31\%, 22.68\%{]} \\
\bottomrule
\end{tabularx}
\endgroup

The raw gradient is monotone and economically visible. The pre-specified
at-least-one minus zero difference is 2.81 percentage points. A
stock-cluster bootstrap produces a 95\% interval of 1.86-3.78 percentage
points. Relative to the count-zero group, the at-least-one group has
1.16 times the future-spike incidence; the at-least-three group has 1.26
times the incidence.

\begin{figure}
\centering
\includegraphics[width=0.7\textwidth,height=\textheight]{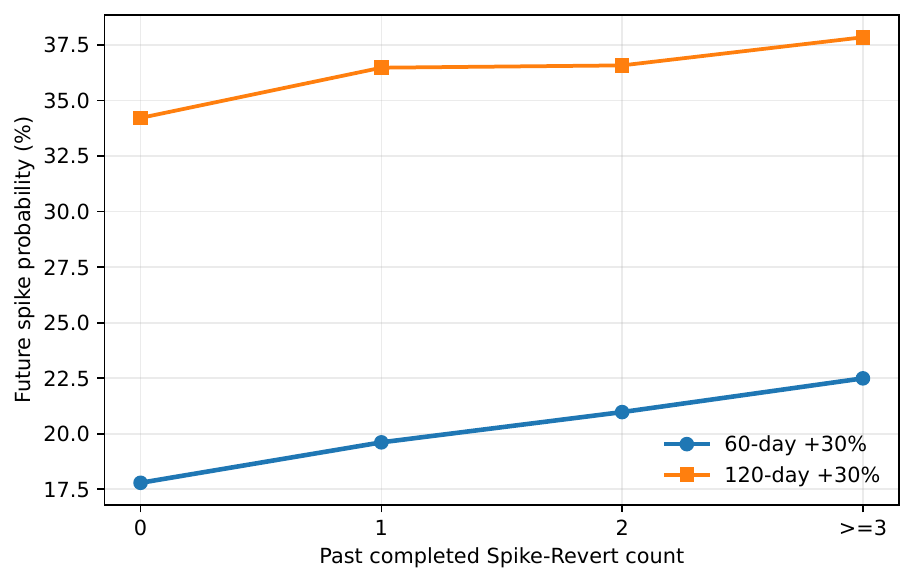}
\caption{Raw future-spike probabilities by completed historical event
count.}
\end{figure}

\hypertarget{overlap-and-definition-robustness}{%
\subsection{6.2 Overlap and definition
robustness}\label{overlap-and-definition-robustness}}

The 20-day periodic panel preserves the gradient: 17.90\%, 19.76\%,
21.09\%, and 22.89\% for the four count groups. Thus the daily result is
not mechanically produced by adjacent duplicate observations.

Across the 12 completed one-at-a-time definition rows, the at-least-one
minus zero difference remains positive, ranging from approximately 1.13
to 5.42 percentage points. The RMB 8 cutoff, recomputed directly from
the raw point-in-time cache, expands the labeled sample to 3,647,407
stock-days and produces a difference of 1.84 percentage points. The
effect is larger under a lower spike threshold and under longer
historical lookbacks, but its sign is stable. These checks support the
existence of a raw recurrence pattern, not its structural
interpretation.

The probability difference is about 4.10 percentage points with an RMB 3
cutoff and 1.13 percentage points with a 40\% spike threshold. Lower
spike thresholds classify more speculative episodes and produce a larger
raw gradient. Longer lookbacks also increase separation because they
capture persistent high-event histories. This sensitivity motivates the
750-day baseline and argues against treating the count as permanent.

\hypertarget{timing}{%
\subsection{6.3 Timing}\label{timing}}

Future-spike incidence is non-monotone in time since the last completed
event. Never-event observations have a 17.79\% rate; the rate rises to
28.19\% in the 61-120 trading-day bucket, falls to 21.91\% during days
121-250, and approaches the never-event rate beyond 500 days. The
pattern is consistent with state-dependent timing rather than a constant
hazard.

\begin{figure}
\centering
\includegraphics[width=0.7\textwidth,height=\textheight]{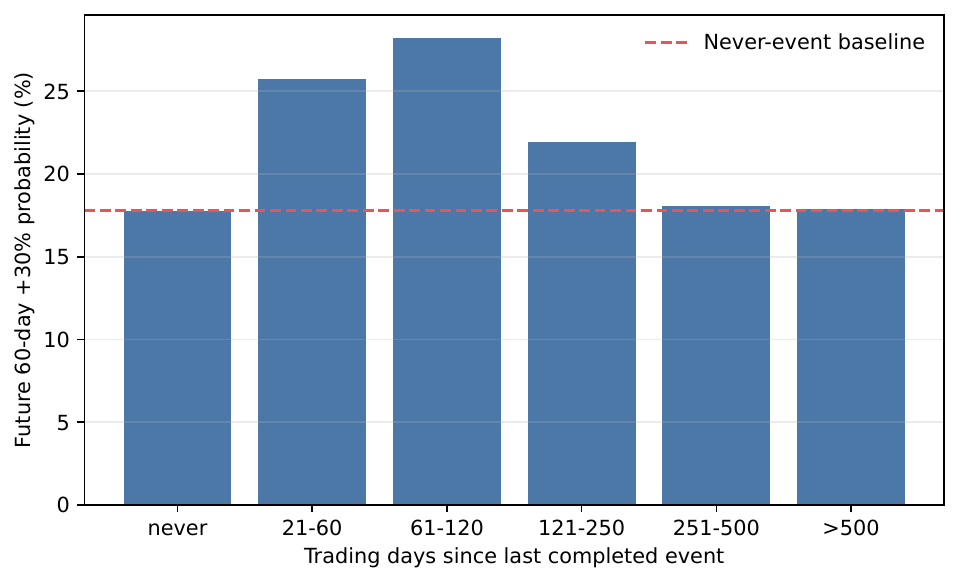}
\caption{Empirical future-spike probability by trading days since the
last completed event.}
\end{figure}

Calendar heterogeneity is substantial. The unconditional event rate
exceeds 50\% for some low-price observations during 2015 but is below
10\% in several other years. Count gradients also change shape across
years. This heterogeneity explains why calendar fixed effects alter the
coefficient and why the broad-panel pattern is not a time-invariant law.

The year-by-count table makes the composition issue concrete. In 2018
and 2019, future-spike rates generally decline as counts rise, whereas
2024 and 2025 display strong positive gradients over well-populated
count cells. In 2024, the rate moves from 25.29\% at count zero to
31.59\%, 40.20\%, and 47.42\% at counts one, two, and three; in 2025 the
corresponding first four rates are 14.72\%, 20.63\%, 23.87\%, and
27.56\%. By contrast, 2018 declines from 19.24\% to 16.68\%, 11.37\%,
and 6.65\%. These shifts rule out a simple constant-hazard
interpretation and show why pooled precision alone is insufficient.

Small cells require restraint. Very high counts in individual years
sometimes produce extreme rates, but those cells can contain only dozens
of observations and a narrow set of stocks. The main paper therefore
pools counts at three or more and uses stock-cluster inference rather
than emphasizing annual extremes. Calendar results serve as
heterogeneity diagnostics, not independent discoveries.

\hypertarget{controls}{%
\subsection{6.4 Controls}\label{controls}}

\begingroup
\small
\begin{tabularx}{\textwidth}{@{}Xrrrrr@{}}
\toprule
Model & Count coefficient & Clustered SE & p-value & N & Stocks \\
\midrule
Full-panel count only & 0.0935 & 0.0126 & \textless0.001 & 1,518,374 &
1,983 \\
Covered-sample count only & 0.0871 & 0.0246 & \textless0.001 & 445,460 &
610 \\
Price/market-cap/float-cap/turnover & -0.0143 & 0.0232 & 0.536 & 445,460
& 610 \\
Full controls + calendar/industry FE & -0.0658 & 0.0240 & 0.006 &
445,460 & 610 \\
Full controls + recency & -0.0651 & 0.0375 & 0.083 & 445,460 & 610 \\
\bottomrule
\end{tabularx}
\endgroup

The positive raw count coefficient also appears in a count-only
regression on the covered sample, showing that coverage selection alone
does not create the attenuation. It disappears after point-in-time
price, market capitalization, circulating capitalization, and turnover
are added. With price-base and calendar/industry effects, the
coefficient turns negative; when recency and its missingness indicator
are also included, the coefficient remains negative but is only
marginally significant. On the complete-valuation/industry subsample,
raw group probabilities rise from 16.88\% to 18.47\% and 21.00\%, then
fall to 19.74\% in the highest group. The controlled evidence therefore
does not support a stable monotone stock-level susceptibility.

\begin{figure}
\centering
\includegraphics[width=0.78\textwidth,height=\textheight]{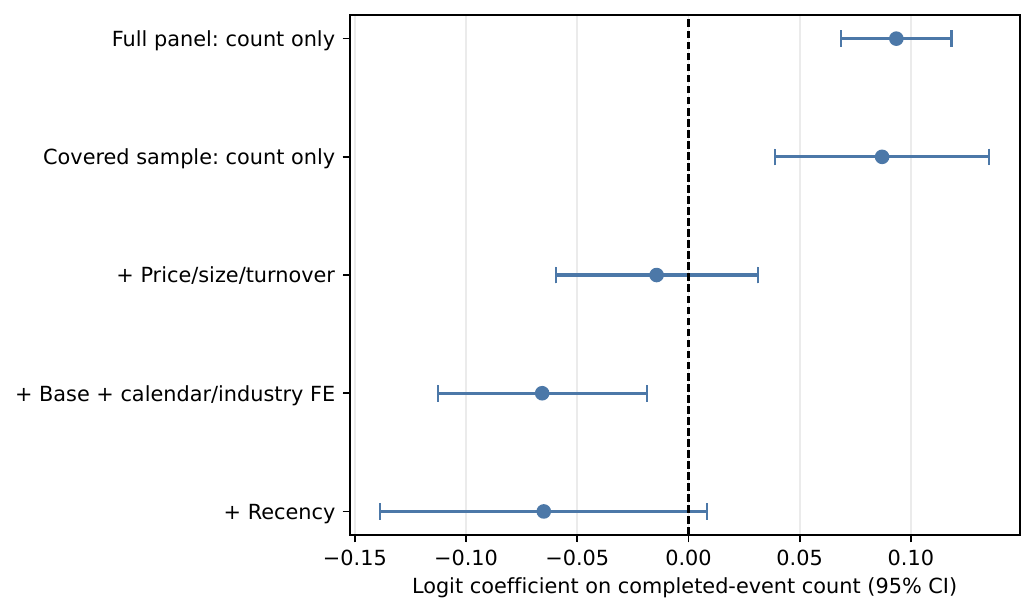}
\caption{Count coefficient across the nested control sequence.}
\end{figure}

The attenuation is economically interpretable. Low nominal price, small
capitalization, turnover, and distance from a historical price base
describe a state in which extreme positive returns are more likely.
Historical event counts summarize repeated entry into that state. Once
current state and market composition are modeled, an additional
completed event does not increase future odds. Because valuation
coverage is incomplete, this is a boundary condition rather than a
universal negative estimate.

\hypertarget{chronological-prediction}{%
\subsection{6.5 Chronological
prediction}\label{chronological-prediction}}

The raw-feature model has AUC 0.551 and Brier score 0.170 in 2020-2026.
Its top predicted decile realizes a 30.91\% event rate versus a 20.84\%
test baseline, a lift of 1.48. The complete-control model, trained and
tested on covered observations, has AUC 0.552, Brier score 0.162, and
top-decile lift of 1.50. Both models possess limited ranking
information: a top-decile lift can coexist with weak overall
discrimination, so neither result establishes a deployable timing
strategy.

\begin{figure}
\centering
\includegraphics[width=0.7\textwidth,height=\textheight]{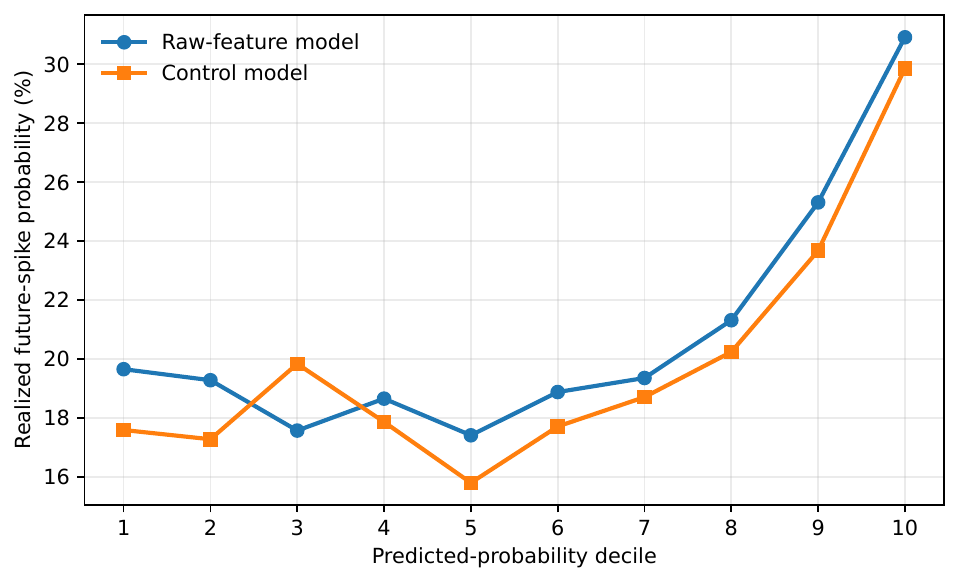}
\caption{Realized future-spike incidence by OOS predicted-probability
decile.}
\end{figure}

Calibration is imperfect. Middle score deciles are not strictly ordered
by realized incidence, while the upper tail shows clearer separation.
This explains the coexistence of an attractive top-decile lift and an
AUC near 0.55. A trading strategy would additionally require execution
prices, turnover, price-limit constraints, and costs; none is inferred
from classification metrics.

The train-test sample sizes further qualify interpretation. The raw
chronological exercise estimates on 551,141 observations through 2019
and evaluates 967,233 observations from 2020 onward. The
complete-control exercise uses 167,946 training and 277,514 test
observations. Both test periods include multiple market environments,
but they are not independent market replications because observations
share securities and institutional rules across the split. The exercise
demonstrates temporal transport within the Chinese A-share setting, not
universal model portability.

Brier scores should be read relative to each test sample's base rate.
The raw model records 0.170 against a 20.84\% event baseline; the
control-sample model records 0.162 against a 19.86\% baseline. Because
the samples differ, the lower controlled-model Brier score does not by
itself establish model superiority. The appropriate conclusion from both
exercises is similar: predicted probabilities contain some upper-tail
concentration but limited overall separation.

\hypertarget{interpretation}{%
\section{7. Interpretation}\label{interpretation}}

The evidence distinguishes three claims. First, the historical pattern
is recurrent in the unconditional data: repeated completed episodes are
associated with higher subsequent extreme-return incidence. Second, this
recurrence is not robustly stock-structural. Point-in-time price, size,
turnover, base-position, recency, calendar, and industry composition
absorb or reverse the count effect in the covered sample. Third,
predictive content is modest. A top-decile lift remains, but AUC values
near 0.55 do not support a strong timing strategy.

These findings caution against mechanical pattern extrapolation.
Historical Spike-Revert counts may identify stocks that repeatedly enter
a high-turnover, low-price, high-speculation state, but the count itself
is not a stable independent characteristic once those states are
modeled. The result is consistent with limits to simple visual
prediction and provides a transparent empirical boundary for a common
market belief.

The findings also clarify the relation to manipulation.
Enforcement-based studies connect price and liquidity dynamics to
illegal conduct because they observe validated cases. Our design does
not. A recurring price pattern may arise from changing beliefs,
attention, liquidity shocks, market rules, or coordinated conduct.
Without external labels, treating all episodes as manipulation would
confound observable outcomes with unobserved intent.

From a regulatory perspective, the state-based interpretation shifts
attention from static blacklists to changing combinations of low price,
turnover, valuation, distance from historical ranges, and recent extreme
events. For investor education, the result shows how a historical chart
can contain real unconditional regularity yet fail as an independent
forecast once contemporaneous conditions are considered.

For market surveillance, the implication is methodological rather than
operational. A historical event count could be one input to a dynamic
monitoring system, but its raw association should not be converted into
an allegation or automatic alert without conditioning on current
liquidity and market state. A defensible monitoring model would validate
false-positive rates against independently labeled outcomes and would
distinguish unusual trading from unlawful conduct. Our results show why
a static list based only on past charts is likely to concentrate
ordinary low-price and high-turnover exposure alongside any genuinely
unusual cases.

\hypertarget{why-raw-recurrence-can-coexist-with-controlled-attenuation}{%
\subsection{7.1 Why raw recurrence can coexist with controlled
attenuation}\label{why-raw-recurrence-can-coexist-with-controlled-attenuation}}

The raw probability table and the controlled regressions answer
different questions. The table compares observations grouped by a
cumulative historical summary. Stocks in the high-count group have
repeatedly occupied states in which large moves are feasible, and the
group composition consequently differs along nominal price, scale,
turnover, price location, calendar time, and industry. The count can
therefore be a useful proxy even if it is not an autonomous driver. The
controlled sequence asks whether two otherwise comparable covered
observations differ because one has one additional completed episode.
Our estimates say that this incremental contrast is approximately zero
after basic characteristics and is unstable under richer controls.

This distinction is closely related to omitted-variable reasoning. A
positive raw gradient need not be spurious in the sense of a data error:
it accurately describes the sample. It can nevertheless be unsuitable
for structural interpretation because a backward-looking count
aggregates past exposure to omitted states. The covered-sample sequence
is particularly informative here. Merely restricting the data to
observations with valuation fields leaves a positive count coefficient,
so the change is not explained by dropping uncovered rows alone. The
attenuation occurs when contemporaneous characteristics enter on that
same sample.

The negative coefficient in the richest specification should also be
interpreted conservatively. It could reflect residual mean reversion
conditional on a very similar current state, but it may also arise from
collinearity among event count, recency, price-base variables, and fixed
effects. Its magnitude changes and its significance weakens when recency
is added. The stable conclusion is rejection of a positive independent
susceptibility; a universal protective effect of prior episodes would go
beyond the evidence.

\hypertarget{state-dependence-and-competing-mechanisms}{%
\subsection{7.2 State dependence and competing
mechanisms}\label{state-dependence-and-competing-mechanisms}}

Several mechanisms are compatible with the observed non-monotone timing
profile. Investor attention may persist after a conspicuous move but
require time to rebuild after the reversal. Turnover and disagreement
may remain elevated for several months. Alternatively, institutional
constraints and price limits may cause a sequence of attention, cooling,
and renewed participation. The peak in days 61-120 and convergence after
500 days fit such transitory mechanisms better than a constant
firm-specific hazard.

The design does not adjudicate among these channels. A direct attention
test would require search intensity, news, social-media discussion,
account composition, or investor-level trading. A disagreement test
would benefit from analyst forecasts or order-book measures, while a
manipulation test requires adjudicated cases or surveillance records. We
therefore use the timing evidence to discipline interpretations rather
than to select a mechanism. In particular, the evidence is compatible
with speculative-state recurrence but does not prove coordinated
behavior.

\hypertarget{statistical-prediction-versus-implementable-investment-value}{%
\subsection{7.3 Statistical prediction versus implementable investment
value}\label{statistical-prediction-versus-implementable-investment-value}}

The prediction exercise separates ranking performance from an
implementable return strategy. FutureSpike30\_60 is an occurrence label:
it records whether the adjusted price ever crosses a threshold during
the next 60 trading days. It does not specify an entry rule, exit rule,
holding period, or realized execution price. A stock can trigger the
label after a substantial interim loss, or reach the threshold on a
limit-up day when execution is difficult. Conversely, a correct low
probability need not correspond to a profitable short position because
short selling is constrained.

For this reason, top-decile lift is reported as evidence of
concentration, not profit. AUC near 0.55 means that a randomly selected
future-event observation is ranked above a randomly selected non-event
observation only modestly more often than chance. The high base rate in
low-priced observations can produce a visually attractive top-decile
incidence even with weak global ranking. Transaction costs, suspension
risk, price-limit rules, capacity, and the inability to transact at the
detected maximum would all need to be incorporated before making an
investment claim.

\hypertarget{additional-analyses-and-design-choices}{%
\section{8. Additional analyses and design
choices}\label{additional-analyses-and-design-choices}}

\hypertarget{thresholds-and-economic-meaning}{%
\subsection{8.1 Thresholds and economic
meaning}\label{thresholds-and-economic-meaning}}

The baseline parameters intentionally balance economic salience and
sample size. A 30\% rise over 20 trading days is large enough to
distinguish an extreme move from ordinary monthly volatility but common
enough to support event-history groups. The 70\% retracement condition
requires most of the preceding rise to disappear. A 750-trading-day
lookback, approximately three trading years, treats histories as
depreciating rather than permanent. The one-at-a-time matrix shows that
the raw sign is not an artifact of exactly one parameter vector, while
the change in effect size across thresholds confirms that the count is a
measurement construct rather than a natural constant.

One-at-a-time variation has advantages and limits. It makes each
comparison interpretable and avoids an unrestricted grid search in which
favorable cells are selected after the fact. It cannot map all
interactions among event window, threshold, retracement, and lookback.
We therefore do not describe the largest difference as an optimized
estimate. The baseline, non-overlapping result, and nested controls
retain priority over any particular robustness row.

\hypertarget{information-timing}{%
\subsection{8.2 Information timing}\label{information-timing}}

Information availability is central to the paper. A threshold crossing
at date (s) is not itself a completed episode. The procedure first
permits local peak identification and then observes a full post-peak
reversal window. Even if the 70\% threshold is crossed early, the
baseline availability date remains the end of the fixed observation
window. At date (t), the historical count includes only episodes whose
information date precedes (t). The future label begins at (t+1), thereby
excluding the observation-day return.

This conservative convention costs immediacy but improves comparability.
If quickly reversing episodes became available earlier than slowly
reversing episodes, the feature would combine event severity with
heterogeneous information lags. Fixing the availability rule also makes
synthetic no-look-ahead tests straightforward. The result is a genuine
ex ante classification exercise based on information that could have
been assembled at the observation date.

\hypertarget{missing-controls-and-external-validity}{%
\subsection{8.3 Missing controls and external
validity}\label{missing-controls-and-external-validity}}

The 29.63\% valuation coverage is the most important empirical
constraint. Complete-case regressions can differ from the broad panel
because covered stocks and dates may not be representative. Our nested
sequence addresses one component of this issue: the positive coefficient
survives when the sample alone is restricted. It does not prove that the
controlled coefficient would be identical under full coverage.
Missingness could interact with covariates or event histories in ways
the available data cannot reveal.

Accordingly, the paper treats the raw and controlled estimates as
complementary rather than choosing one as the only truth. The broad
panel establishes the unconditional regularity across nearly two
thousand stocks. The covered panel demonstrates that the regularity is
not independently positive in a substantial point-in-time subsample once
conventional characteristics are observed. Replication with complete
valuation histories would sharpen external validity and is the
highest-priority data extension.

\hypertarget{reproducibility-and-researcher-degrees-of-freedom}{%
\subsection{8.4 Reproducibility and researcher degrees of
freedom}\label{reproducibility-and-researcher-degrees-of-freedom}}

The analysis preserves raw annual exports, manifests, processing
scripts, frozen configuration files, aggregated tables, and automated
tests. No detected event is manually deleted on the basis of its
outcome. Missing forward windows are retained as missing rather than
recoded as no event. The main group boundaries, thresholds, prediction
split, and control sequence are recorded before the submission tables
are generated.

These practices cannot eliminate every research choice. Event studies
inevitably choose horizons, thresholds, de-duplication rules, and
eligibility screens. Their purpose is instead to make those choices
visible and to reduce the scope for outcome-contingent revision. The
paper's central inference is deliberately robust to the failure of H2:
reporting that controls absorb an appealing raw pattern is an empirical
result, not a specification to be hidden.

\hypertarget{limitations-and-robustness-agenda}{%
\section{9. Limitations and robustness
agenda}\label{limitations-and-robustness-agenda}}

The main limitation is valuation coverage: market-cap and turnover
controls are available for 29.63\% of eligible panel rows, so the
full-control model is a selected complete-case subsample. Industry
coverage is 99.23\%. We disclose this limitation and report both the
broad raw panel and covered-sample results rather than silently deleting
missing observations.

Outcomes overlap at the daily frequency, although the 20-day periodic
panel produces a similar raw gradient. Future work should add
alternative fixed-effect structures, formal survival diagnostics,
external manipulation/enforcement labels, and another market or data
vendor for external validation. The paper does not claim that detected
episodes are manipulation, nor does it provide a trading backtest as
evidence of the main hypothesis.

Several further limitations matter. First, the RMB 5 cutoff is nominal
and time dependent; inflation-adjusted or cross-sectional price
quantiles could be alternatives. Second, peak and reversal windows
discretize a continuous process. Third, daily valuation files cover
29.63\% of eligible rows and missingness may be non-random. Fourth,
industry is observed annually rather than daily. Fifth, OOS evaluation
concerns probability prediction, not risk-adjusted returns.

The paper nevertheless has design advantages: exact point-in-time event
availability, strict forward labels, a long sample spanning multiple
regimes, a non-overlapping panel, common-sample controls, and a
narrative that does not depend on rescuing significance through
parameter search.

Additional tests would strengthen causal and external interpretation.
Two-way stock and date fixed effects could isolate within-stock changes
more aggressively, although slowly moving count variables and
high-dimensional nonlinear models create computational and
interpretation challenges. Competing-risk or discrete-time hazard models
could model the timing of first future threshold crossing rather than
collapsing the window into a binary outcome. Placebo outcomes defined
before the observation date would provide another leakage diagnostic.
Alternative universes based on cross-sectional nominal-price ranks could
reduce the time dependence of a fixed RMB cutoff.

External validation is equally important. The current sample spans
several Chinese market regimes, but it is one institutional setting and
one licensed data source. Replication in another retail-oriented market
would reveal whether the pattern is specific to price-limit rules,
investor composition, or A-share listing institutions. Linking detected
episodes to regulatory actions, announcements, social attention, or
investor-type flows would allow mechanisms to be tested rather than
inferred from price paths.

Measurement can also be enriched without changing the paper's central
logic. The binary future label discards the time to threshold and the
path taken before threshold crossing. A multi-outcome design could
separately model rapid limit-up sequences, gradual appreciations, and
increases followed by immediate reversal. Continuous-time or
discrete-time hazard specifications could account for censoring and
allow calendar state to vary over the forward window. Such models would
be most useful after complete control coverage is obtained; otherwise
greater econometric complexity would not resolve the primary
data-selection limitation.

\hypertarget{conclusion}{%
\section{10. Conclusion}\label{conclusion}}

Low-priced Chinese A-share stocks with more completed historical
Spike-Revert episodes display a clear raw increase in the probability of
another extreme price spike. Yet the count gradient does not survive
available point-in-time characteristics and calendar/industry controls
on the covered sample, and chronological discrimination is modest. The
most defensible conclusion is therefore not that some stocks possess an
immutable recurrent-spike trait, but that visually recurrent episodes
largely identify recurring observable market states. Transparent
decomposition of this intuitive pattern provides useful evidence even
when the apparent anomaly does not survive controls.

More broadly, the study illustrates a useful sequence for evaluating
chart-based market beliefs. First establish whether the visual pattern
exists under point-in-time construction. Then examine overlap, timing,
and definition sensitivity. Next compare the raw relation with a
common-sample control sequence and finally test chronological stability.
Under that sequence, the recurrent-spike belief contains a real
unconditional signal but fails the stronger test of stand-alone
susceptibility. The empirical boundary is the contribution.

\hypertarget{appendix-a.-sample-construction-and-variable-map}{%
\section{Appendix A. Sample construction and variable
map}\label{appendix-a.-sample-construction-and-variable-map}}

The analysis moves from licensed raw observations to an estimation panel
in a fixed order. The raw cache contains 22,192,310 code-date rows and
5,485 unique codes. Point-in-time nominal-price, ST, and pause filters
yield 1,667,645 eligible stock-days and 2,029 stocks. Requiring a
complete 60-trading-day forward window yields 1,518,374 primary
observations and 1,983 stocks. Historical construction detects 56,736
candidate episodes, of which 32,122 satisfy the completed-reversal
definition. Valuation and industry merging leaves 445,460
complete-control observations and 610 stocks. The chronological
complete-control split contains 167,946 training and 277,514 test
observations.

\begingroup
\small
\begin{tabularx}{\textwidth}{@{}
  >{\raggedright\arraybackslash}p{0.22\textwidth}
  >{\raggedright\arraybackslash}X
  >{\raggedright\arraybackslash}p{0.22\textwidth}@{}}
\toprule
Variable & Definition & Information date \\
\midrule
FutureSpike30\_60 & One if the maximum adjusted-price gain from day t+1
through t+60 is at least 30\% & Realized after t; outcome only \\
PastSpikeRevertCount & Number of completed qualifying events whose
threshold dates lie in the trailing 750 trading days & Only after each
event's full reversal window ends \\
\shortstack[l]{TimeSinceLast\\SpikeRevert} & Trading days since the most recent completed
event became available & Observation date t \\
nominal\_price & Unadjusted close used for eligibility and as a control
& Observation date t \\
market\_cap & Total market capitalization & Observation date t \\
\shortstack[l]{circulating\_market\_\\cap} & Tradable-float market capitalization &
Observation date t \\
turnover\_ratio & Daily share turnover & Observation date t \\
BaseWidth & Trailing adjusted-price 80th-minus-20th percentile, scaled
by the trailing median & Observation date t \\
CurrentBaseDistance & Absolute distance of current adjusted price from
the trailing median, scaled by that median & Observation date t \\
industry\_code & Dated industry classification from the available annual
snapshot & Contemporaneous annual classification \\
\bottomrule
\end{tabularx}
\endgroup

The sample counts are deliberately reported at several stages. The
number of raw codes is not the number of eligible A-share firms: the
annual-list union contains codes that never enter the point-in-time
low-price universe, and the common calendar skeleton contains
structurally missing rows outside a security's valid trading history.
The primary panel counts only valid, eligible observations. The control
sample then imposes an additional data-availability condition and is
never substituted silently for the broad panel.

\hypertarget{appendix-b.-frozen-one-at-a-time-definition-matrix}{%
\section{Appendix B. Frozen one-at-a-time definition
matrix}\label{appendix-b.-frozen-one-at-a-time-definition-matrix}}

The table below reports the raw at-least-one minus zero contrast for
each frozen row. The baseline appears once; every other row changes
exactly one component. The purpose is sign and magnitude assessment, not
selection of the largest estimate.

\begingroup
\small
\begin{tabularx}{\textwidth}{@{}>{\raggedright\arraybackslash}p{0.18\textwidth}Xrrr@{}}
\toprule
Changed component & Value & Labeled N & Stocks & Difference (pp) \\
\midrule
Baseline & RMB 5; 20d; 30\%; 70\%; 750d & 1,518,374 & 1,983 & 2.80 \\
Price cutoff & RMB 3 & 337,585 & 815 & 4.10 \\
Price cutoff & RMB 8 & 3,647,407 & 3,154 & 1.84 \\
Spike window & 10 days & 1,518,374 & 1,983 & 2.26 \\
Spike window & 40 days & 1,518,374 & 1,983 & 2.28 \\
Spike threshold & 20\% & 1,518,374 & 1,983 & 5.42 \\
Spike threshold & 40\% & 1,518,374 & 1,983 & 1.13 \\
Retracement threshold & 50\% & 1,518,374 & 1,983 & 3.11 \\
Retracement threshold & 60\% & 1,518,374 & 1,983 & 2.74 \\
Retracement threshold & 80\% & 1,518,374 & 1,983 & 2.53 \\
Historical lookback & 500 days & 1,518,374 & 1,983 & 3.68 \\
Historical lookback & 1,000 days & 1,518,374 & 1,983 & 5.03 \\
\bottomrule
\end{tabularx}
\endgroup

Changing the price cutoff alters eligibility and hence sample size;
changing the event definition or historical lookback changes the count
assignment but retains the baseline eligible rows and primary outcome.
The exact baseline estimate in the core grouped table is 2.81 percentage
points after rounding from its group probabilities and bootstrap
contrast, while the matrix difference rounds to 2.80 because it is
computed directly from the binary at-least-one grouping. This immaterial
display difference does not affect inference.

\hypertarget{appendix-c.-hypothesis-disposition-and-reporting-boundaries}{%
\section{Appendix C. Hypothesis disposition and reporting
boundaries}\label{appendix-c.-hypothesis-disposition-and-reporting-boundaries}}

H1 is supported descriptively: every reported raw grouping and
definition row has a positive at-least-one contrast, and the baseline
count groups are monotone. H2 is not supported: on the common covered
sample, basic observable characteristics reduce the count coefficient to
-0.0143 with p=0.536, and richer specifications do not restore a
positive effect. H3 is supported as a descriptive timing fact because
incidence varies markedly and non-monotonically with recency. H4
receives limited support: chronological top-decile concentration is
economically visible, but AUC near 0.55 indicates weak global
discrimination.

These dispositions impose four reporting boundaries. First, the paper
claims recurrence in observable price paths, not manipulation. Second,
it claims a probability association, not positive expected returns.
Third, it does not interpret the richest negative coefficient as causal.
Fourth, it does not compare raw and control-model AUCs as if they were
estimated on identical samples. The contribution rests on the sequence
from intuitive unconditional evidence to its controlled boundary
condition.

\end{document}